# Subnanometer interlayer bridges phonons and enhances interfacial thermal conductance across bonded Si/diamond

Yuan Yin[1], Zhetong Liu[1], Zhuo Miao[2], Ge Yin[3], Bingyao Liu[1], Lei Liu[3,6], Weidong Zheng[2], Zhenzhong Wang[4*], Peng Gao[1,5,6,7 *]

[1] International Center for Quantum Materials and Electron Microscopy Laboratory, School of Physics, Peking University, Beijing 100871, China.

[2] Thermal Science Research Center, Shandong Institute of Advanced Technology, Shandong 250103, China

[3] School of Materials Science and Engineering, Peking University, Beijing 100871, China.

[4] Suzhou Ultra-wafer Co., Ltd., Jiangsu 215100, China

[5] Tsientang Institute for Advanced Study, Zhejiang 310024, China.

[6] Interdisciplinary Institute of Light-Element Quantum Materials and Research Center for Light-Element Advanced Materials, Peking University, Beijing 100871, China

[7] Beijing Key Laboratory of Quantum Devices, Peking University, Beijing 100871, China

E-mail: zzwang@ultrawafer.com; pgao@pku.edu.cn

# Abstract

Thermal management now limits advanced information technologies from logic to memory. Diamond is a leading near-junction heat-spreader, yet that gain is set by the semiconductor/diamond interfacial thermal resistance. Here, we use room-temperature surface-activated bonding with single-sided Si activation, followed by post-bonding annealing, to obtain a bonded Si/diamond interface with a 0.98 nm interlayer and a record interfacial thermal conductance (ITC) of 200.7 MW $m^{-2}$ $K^{-1}$ among non-epitaxial structures. Spatially resolved plasmon, core-loss and vibrational electron energy loss spectroscopy show the as-bonded amorphous Si (a-Si) interlayer of 4.88 nm, with softer, weaker vibrational modes than crystalline Si. Annealing partly recrystallizes and thins it to 0.98 nm, lowering its thermal resistance. This interlayer is a-SiC-like, with stronger Si–C bonds and new modes bridging phonons across Si/diamond. Together, these changes raise the ITC ~2.9-fold. These results identify phonon engineering of the interlayer through thickness and chemistry as key to near-junction diamond cooling.

# Introduction

As the power density of integrated circuits continues to rise, self-heating increasingly limits chip performance and reliability[1]. At advanced technology nodes, hotspot heat fluxes have reached the kW $cm^{-2}$ range[2,3] . Compounding this, the heat-dissipation path is itself thermally resistive. In a conventional chip, heat generated in the device layer must cross the interface and silicon substrate with limited thermal conductivity (κ~148 W $m^{-1}$ $K^{-1}$) before reaching the package-level heat-dissipation path[4,5]. These constraints have prompted efforts to integrate high-thermal-conductivity materials to enhance near-junction cooling[1,6]. Chief among them is single-crystal diamond, which combines the highest known thermal conductivity among bulk materials (~2200 W $m^{-1}$ $K^{-1}$, ~15 times that of Si) with excellent electrical insulation (a bandgap of ~5.5 eV)[7,8] . Near-junction diamond heat spreaders built on this combination have been demonstrated in GaN-based devices[9–11], and are now being extended to Si-based chips[12–15]. Yet whether this material advantage can be converted into device-level cooling hinges not on the bulk properties, but on the interfacial thermal resistance (ITR) between the semiconductor and diamond[1,16]. To quantify this penalty: an ITC of 100 MW $m^{-2}$ $K^{-1}$ corresponds to an ITR of 10 $m^2$ K $GW^{-1}$, which is equivalent to that of a 22-μm-thick diamond layer with κ of 2200 W $m^{-1}$ $K^{-1}$. If the conductance drops to 10 MW $m^{-1}$ $K^{-1}$, the equivalent thickness exceeds 200 μm. Set against the few-hundred-micrometer thickness of a practical heat spreader, even the former value is not negligible, while the latter may even exceed the thermal resistance of diamond itself. Thus, across the range of ITCs reported for Si/diamond interfaces, the ITR can dominate the overall cooling performance, and enhancing the thermal conductance across this interface is the key to unlocking the full cooling potential of diamond[17–19].

Growing high-quality diamond directly on Si presents substantial materials and processing challenges. Chemical vapour deposition of diamond typically requires temperatures of 700-900 °C and a hydrogen-plasma environment, which may cause etching of the Si surface and the formation of voids that impede heat transfer [20,21]. The large lattice and coefficient of thermal expansion mismatch (~ 2.6 ppm $K^{-1}$ for Si and ~1.1 ppm $K^{-1}$ for diamond) further complicate the control of interfacial defects and residual stress[22,23]. Besides, it is difficult to engineer the interface without compromising the growth crystallinity. By contrast, surface-activated bonding (SAB) at room temperature offers a unique opportunity to engineer the interlayer while keeping both bulk crystals intact. Engineered interlayers can be introduced by in-situ ion sputtering, ex-situ epitaxy or film deposition before bonding, without degrading the bulk quality [24–26]. Previously reported SAB-fabricated Si/diamond interfaces differ in interlayer thickness and crystallinity, showing ITCs ranging from about 70 to 133 MW $m^{-1}$ $K^{-1}$ [27]. This indicates that heat transport across such heterointerfaces is governed not by ideal crystal–crystal contact but by the disordered, compositionally complex interlayer. Generally, two typical effects pull the interlayer design in opposite directions[28–30]. On the one hand, the $\kappa$ of the amorphous layer is only about 1–2 W $m^{-1}$ $K^{-1}$ [31,32], and the thermal resistance of the layer increases linearly with its thickness in a diffusive picture. Thus, thinner is better. On the other hand, the interlayer itself can introduce disorder, elemental diffusion and chemical bonding, which may broaden or reshape the vibrational density of states and enhance phonon transmission across the interface by alleviating the severe phonon mismatch[28,33,34]. That argues for a layer of finite thickness. ITC should therefore depend on the interlayer thickness, crystallinity, composition and bonding together[35]. It remains unclear which of them actually governs ITC, and whether the two competing effects can be improved at once rather than traded off. Conventional thermal techniques such as time-domain thermoreflectance (TDTR) and the $3\omega$ method average over micrometer- to millimeter-scale probe volumes, with no way to tell which part of the layer dominates it.[36,37]. For Si/diamond interfaces, direct evidence tying microscopic features of interlayers to the macroscopic thermal response is scarce, and the heat-carrying phonons within subnanometer-scale interlayers have not, to our knowledge, been resolved experimentally.

Here we use SAB with only the Si side activated, followed by post-bonding annealing. The resulting Si/diamond interfaces reach a record bonded ITC of 200.7 MW $m^{-2}$ $K^{-1}$ measured by TDTR, about 1.5 times the best value reported for SAB-bonded structures[27]. To reveal the underlying mechanism, we used scanning transmission electron microscopy-electron energy loss spectroscopy (STEM-EELS) to resolve and compare the spatial distribution, bonding states and vibrational modes of the interlayer before and after annealing. The as-bonded interlayer is 4.88 nm of mostly amorphous Si (a-Si), with ITC of 69.9 MW $m^{-2}$ $K^{-1}$. After annealing at 1000 °C for 2 h, the softened and weaker vibrational modes of the as-bonded a-Si partially recover their crystalline characters, accompanied by thinning of the interlayer to 0.98 nm. Moreover, an a-SiC-like component becomes more pronounced, confined to a narrower region, with stronger Si–C bonding and new vibrational modes that resemble SiC phonons and bridge the vibrational gap between Si and diamond. The former change lowers the layer’s own thermal resistance, and the latter enhances phonon transmission across the interface. These results link the interlayer’s thickness, crystallinity, chemical bonding and local vibrations to macroscopic heat transport, offering a design principle for interface phonon engineering for semiconductor heterostructures.

# Results

## 1. Single-sided activation bonding and formation of a subnanometer interlayer

The bonding process is illustrated in **Fig. 1a**. An 8 mm × 8 mm (001) single-crystal diamond was mounted on a custom laser-cut 6-inch Si template, which was then bonded to a 6-inch (001) Si wafer. The template was designed to fit the bonding equipment and align the in-plane [110] directions of diamond and Si. In an ultrahigh-vacuum chamber (pressure $< 5 \times 10^{-6}$ Pa), the Si wafer was first bombarded with Ar ions for 30 s to remove the native oxide and then activated for 90 s with the same Ar ion beam at an accelerating voltage of 1.5 kV and a current of 100 mA. During activation, amorphous Si was sputter-deposited onto the polished diamond surface simultaneously. After fine alignment, a uniaxial load of 10,000 N was applied over the full area of the 6-inch wafer to complete room-temperature bonding. Further details are given in the **Methods**. Exploiting the tendency of Si to form dangling bonds and to participate in interfacial bonding[38], we adopt a single-sided surface activation strategy: only the Si wafer surface is bombarded, and the Ar ion beam simultaneously sputters Si atoms from that surface onto the diamond. Thus, it provides reactive Si on both surfaces to promote bonding. This single-sided scheme was designed to keep the interlayer predominantly amorphous Si and to suppress the thick amorphous carbon layer that conventional double-sided activation forms on diamond, which is difficult to recrystallize under post-bonding annealing conditions and that adds thermal resistance. The Si-rich amorphous layer can instead undergo solid-phase epitaxial growth (SPEG) from the adjacent crystalline Si, offering a route to thin the interlayer within the annealing thermal budget[39,40]. The bonded specimen shown in the grey box and enlarged inset of **Fig. 1a** exhibits no visible bonding voids. To promote recovery from ion-induced interfacial damage, we annealed the bonded samples in vacuum at 1000 °C for 2 h.

The Si layers of the as-bonded and annealed samples were mechanically ground to approximately 3–4 μm without observable debonding at the Si/diamond interface. Cross-sectional inspection by focused ion beam–scanning electron microscopy (FIB-SEM) revealed planar, continuous interfaces with no apparent delamination or voids in the regions examined, as shown in **Fig.S1**. High-resolution transmission electron microscopy (HRTEM) images further show that the interface remains planar before and after annealing in **Fig. 1b, c**. The amorphous interlayer thickness decreased from 4.88 to 0.98 nm after annealing, with the corresponding statistics given in **Figs.S2** and **S3**. To our knowledge, this is the smallest interlayer thickness reported for a SAB-fabricated Si/diamond interface[23,27,41–43]. Reducing the structurally disordered region to the subnanometer scale is expected to lower its contribution to ITR. The STEM-EELS elemental maps of the as-bonded and annealed interfaces are shown in **Figs. 1d** and **1e,** respectively. In combination with high-angle annular dark-field (HAADF) contrast, these results indicate that, before annealing, there exists a 3.8-nm Si-rich amorphous layer—whose signal is slightly weaker than that of crystalline Si—and a 1.7-nm Si–C interdiffusion layer (defined as the region where the normalized Si and C signals both exceed 0.1). After annealing, the amorphous Si recrystallizes, and the Si–C interdiffusion layer narrows to 1.0 nm.

## 2. Interfacial electronic structure and chemical bonding

HAADF images (left) and simultaneously acquired annular bright-field (ABF) images(right) of the as-bonded and annealed interfaces are shown in **Figs.2a** and **2b**, respectively. The HAADF signal is more sensitive to heavy atoms, while ABF is better suited to imaging light atoms. Therefore, simultaneous acquisition of the two allows precise characterization of heterointerfaces composed of atoms with different masses. The dashed lines mark the amorphous interlayer boundaries identified from the combined images. The annealed sample retains a subnanometer amorphous interlayer, consistent with the HRTEM observations. **Fig.2c** schematically illustrates the SPEG process during annealing. Upon annealing, the Si-rich amorphous layer due to ion damage grows epitaxially from the adjacent crystalline Si and continuously advances towards the diamond side, resulting in a thinning amorphous interlayer.

The low-loss spectra of the interface before and after annealing are shown in **Figs. 2d** and **2e**, with the fitted peaks superimposed as dotted lines. Bulk Si and diamond exhibit main plasmon peaks at 16.9 and 33.2 eV, respectively, while the spectral response evolves continuously between these energies across the interface. We fitted the low-loss spectra by Multiple Linear Least Squares (MLLS) fitting using crystalline Si, amorphous SiC and diamond reference spectra, and the fitting results are shown in **Fig. 2f** (top: as-bonded; bottom: annealed). The fitted a-SiC-like component in the as-bonded sample has an asymmetric spatial profile with a long tail on the Si side and a full width at half maximum (FWHM) of ~3.1 nm. After annealing, the tail recedes, the asymmetry decreases, and the FWHM decreases to ~1.7 nm. During recrystallization, Si atoms are incorporated into the growing crystal as the growth front advances from the Si side, while C atoms become enriched in the shrinking amorphous region. Consequently, the SiC component becomes spatially more localized. Since the collective excitations probed by low-loss EELS are somewhat spatially delocalized, the fitted widths approximate rather than measure the spatial distribution of each spectral component, which should therefore not be taken as true layer thicknesses. Under identical measurement conditions, however, the fitted profiles still track the evolution of the a-SiC-like component qualitatively. To clarify the chemical bonding state of the interface before and after annealing, we acquired the energy-loss near-edge structure (ELNES) of the Si $L_{2,3}$ and C K edges. The Si $L_{2,3}$ core-loss spectra show stronger Si–C bonding features after annealing[44], evidenced by a more pronounced peak at 104.8 eV (**Fig. S4**). Within the detection limit, no O K-edge signal was discernible at the as-bonded interface, consistent with native-oxide removal by the pre-bonding Ar ion bombardment (**Fig. S5**).

## 3. Enhancement of interfacial thermal conductance upon annealing

The measured sample structure is shown in the inset of **Fig. 3a**, in which the Al metal layer acts as the transducer and its reflectivity is temperature dependent. In TDTR, an electro-optically modulated pump beam periodically heats the Al transducer, and a delayed probe beam tracks the ensuing temperature decay[45]. A photodiode and a radiofrequency lock-in amplifier record the in-phase ($V_{in}$) and out-of-phase ($V_{out}$) signals. Thermal parameters are extracted by fitting the delay-dependent signal ratio with a multilayer heat-transport model. For the experimental layer stack, we calculated the sensitivities to four parameters: the Al/Si and Si/diamond ITCs and the thermal conductivities of the Si film and diamond substrate (**Fig. S6**). The calculation shows that the Si/diamond ITC has good signal sensitivity over the delay-time range used for fitting, confirming the reliability of the extracted thermal properties. To minimize the complexity and uncertainty of multi-parameter fitting, we independently measured the Si film and diamond substrate thermal conductivities (**Fig. S7**) and fitted only the two ITCs. The Si film thickness was measured in situ by picosecond ultrasonics. Further details are provided in the **Methods** in the **Supplementary Information**. The blue and red symbols in **Fig. 3a** show the experimental data for the as-bonded and the 1000 °C-annealed samples, respectively. The corresponding solid lines show the best-fit model responses. The dashed and dash-dotted curves show the effect of perturbing the fitted Si/diamond ITC by ±10%. Their apparent separation from the best-fit response further confirms the sensitivity to this parameter. Measurements averaged over three randomly selected locations yield Si/diamond ITCs of 69.9 and 200.7 MW $m^{-2}$ $K^{-1}$ (individual fitted values shown in **Fig. S8**) before and after annealing, respectively—a 2.9-fold enhancement. Based on sensitivity analysis[46], the estimated uncertainties of our measurements of Si/Diamond ITC are 16.0% and 26.7% for the as-bonded and annealed sample, respectively.

**Fig. 3b** compares these values with those reported for bonded and layer-transferred Si/diamond structures. In metal-mediated bonding structures, the intermetallic compound layer—typically hundreds of nanometres to several micrometres thick—combines low thermal conductivity with the thermal resistance of the metal/semiconductor boundaries, severely limiting the effective ITC[17,18,47,48]. Transfer-printed Si/diamond structures rely mainly on van der Waals interactions across the interlayer, and although high-temperature annealing strengthens bonding, the attainable ITC remains limited[19,49–51]. The ITCs of SAB samples, in turn, are often limited by the extra thermal resistance of the amorphous interlayer[27,52]. In this work, single-sided Si activation combined with post-bonding annealing thins the amorphous interlayer to 0.98 nm and yields an ITC of 200.7 MW $m^{-2}$ $K^{-1}$—the highest value reported to date for bonded and transferred Si/diamond systems, to our knowledge.

## 4. Vibrational bridging across the subnanometer interlayer

To understand why the ITC increases so markedly after annealing, we probed the vibrational spectra (**Figs. 4a, b**) near the interface before and after annealing using atomically resolved STEM-EELS[53] and extracted line profiles normal to the interface (**Figs. 4c, d**). We find that, before annealing, the vibrational modes of the amorphous Si region soften by about 5 meV (indicated by the dashed lines with arrows in **Fig. 4c**) and the peak broadens with weaker intensity relative to the crystalline bulk, reflecting weakened Si–Si bonding and a non-uniform bond-length distribution. These spectral features explain why it has low thermal conductivity. After annealing, the amorphous-Si mode softening is no longer resolved (**Fig. 4d**), consistent with recrystallization of the a-Si layer. The highest-energy diamond optical phonons extend deeper into the interlayer and soften by approximately 2 meV near the interface (**Fig. 4d**). This softening reflects the changed local bonding environment and reduced effective force constants as some C–C bonds are replaced by C–Si bonds at the interface. Recrystallization is expected to restore the thermal conductivity of the a-Si region toward the crystalline Si value, thereby reducing the overall ITR. Using a thickness (t) of approximately 3.8 nm and a thermal conductivity $\kappa$ of 1.7 W $m^{-1}$ $K^{-1}$ [31], we estimate the thermal resistance of the Si-rich amorphous region in the as-bonded sample as $t/\kappa \approx 2.2$ $m^2$ K $GW^{-1}$. Annealing lowers the measured ITR from 14.3 to 5.0 $m^2$ K $GW^{-1}$ (corresponding to 69.9 and 200.7 MW $m^{-2}$ $K^{-1}$ ITC mentioned above). Even if recrystallization eliminates the entire thermal resistance from a-Si, it would explain only ~23.7% of the measured reduction. This estimate implies that the measured ITR reduction cannot be attributed solely to the recrystallization of the low-thermal-conductivity amorphous region; vibrational bridging must also contribute.

To identify interfacial vibrational features, we fitted two spectra using bulk Si and diamond phonon spectra acquired far from the interface as the basis set and examined the residuals, which represent interfacial contributions (**Figs. 4e, f**). The as-bonded residuals exhibit interfacial modes labelled A, $\alpha_1$ and $\gamma_1$. The annealed residuals exhibit $\alpha_2$, $\beta_2$ and $\gamma_2$ modes. In the as-bonded state, amorphous Si exhibits vibrational modes at about 54 meV (mode A, marked by the elliptical dashed box). This mode lies lower in energy than its crystalline counterpart and is therefore unfavorable for bridging to the higher-energy phonon modes of diamond. Interfacial $\alpha_1$ and $\gamma_1$ features in the as-bonded sample appear at lower energies than those in the reference crystalline SiC spectrum[33] in **Fig. 4g**. After annealing, mode A weakens, while the interfacial $\alpha_1$ and $\gamma_1$ modes shift upward in energy (to $\alpha_2$ and $\gamma_2$). A new $\beta_2$ mode emerges at the interface at about 70 meV. The peak positions and line shapes of these annealed interfacial features resemble those of the crystalline SiC reference spectrum (**Fig. 4h**), consistent with the stronger Si–C bonding signature in the core-loss spectra. SiC-like modes at intermediate energies between Si and diamond improve the spectral overlap of the interlayer with both crystals and facilitate phonon transmission[29,54].

Taken together, the thermal and spectral measurements support two main contributions to the increase in ITC from 69.9 to 200.7 MW $m^{-2}$ $K^{-1}$. Recrystallization of the Si-rich amorphous region reduces its bulk thermal resistance, while the emergence of SiC-like interfacial vibrational modes—particularly the $\beta_2$ mode— provides additional pathways for phonon transfer between Si and diamond, accompanied by stronger Si–C bonding.

## Discussion

In this work, through the coordinated design of surface activation, which concurrently sputter-deposits the Si interlayer, together with post-bonding annealing, we obtain a subnanometer (0.98 nm) interlayer in bonded Si/diamond interfaces and raise the ITC from 69.9 to 200.7 MW $m^{-2}$ $K^{-1}$. Reported SAB interfaces mostly activate both wafers, giving as-bonded interlayers as thick as 18.5 nm[27], 20 nm[42] and 25 nm[23]. Even after annealing at 1000 °C, these interlayers remain 16 nm[27] and 5.6 nm[23], still 16.3 and 5.7 times the 0.98 nm achieved here. In some cases, annealing instead produces spherical defects on the Si side[41,43], which are not observed in our interfaces. Other routes come closer: hydrophilic bonding[49] and transfer printing[50,55,56] yield thinner interlayers of 1.8 nm and 3–4 nm after annealing, yet residual oxygen at the interfaces prevents any further thinning. Here, single-side activation of the Si wafer can both activate the surface and provide a reactive surface on the diamond side for bonding. In this way, the interlayer remains Si-rich amorphous adjacent to the Si side, with little amorphous carbon, and the Si–C bonding is confined to a narrow interdiffusion zone on the diamond side. This configuration preserves a solid-phase epitaxial growth path, since the annealing can consume the Si-rich amorphous part, whereas a carbon-rich amorphous zone can hardly reform diamond during annealing. Besides, removal of the native oxide before single-sided activation leaves no detectable interfacial oxygen, so annealing recrystallizes the Si-rich region readily and thins the interlayer to ~1 nm. Taking all of the above into consideration, the interlayer thickness can be made extremely thin through careful process design.

For an interface containing an amorphous interlayer, the effective ITR can be decomposed in series into the Si/interlayer ITR, the thermal resistance of the interlayer itself, and the interlayer/diamond ITR. Complete removal of the estimated resistance of the a-Si region could account for less than one-quarter of the measured resistance reduction based on our earlier estimate. This indicates that the contributions of interfacial vibrational modes and bonding cannot be neglected and are likely to be dominant. Theoretical studies have reported that interlayers of ~1.0 nm or less, including SiC[29], amorphous Si[28] and $SiN_x$[34], can enhance Si/diamond ITC by modifying interfacial vibrational spectra and coupling. However, fabricating a bonded interface with such an ultrathin interlayer and resolving buried interfacial vibrational modes are both challenging. To our knowledge, experimental data on the interfacial vibrational spectrum of such Si/diamond systems are still lacking. Here we use spatially resolved vibrational EELS to directly probe the bonded Si/diamond system containing a engineered subnanometer (0.98 nm) interlayer, and correlate the results with the macroscopic thermal response measured by TDTR. The softer, weaker vibrational modes observed in the as-bonded a-Si explain why its thermal conductivity is much lower than that of crystalline Si, whereas the pronounced SiC-like interfacial modes bridge the phonon mismatch and open channels for transmission across the interface.

Thinner is not always better. Once its thickness falls below the decay length of the relevant vibrational modes, phonons cross the layer quasi-ballistically, so the diffusive estimate $t/\kappa$ no longer applies[57]. At this scale, the interlayer is better described as a bonding region that sets transmission between the two lattices than as a resistive slab. This suggests that future interface engineering should aim not merely to minimize the interlayer thickness, but to control its crystallinity, composition and bonding state while maintaining a defined thickness, so that the interlayer better bridges the vibrational spectra of the two sides of the heterointerface. These results provide an interface-level design guidance for developing diamond near-junction heat spreaders in AI chips and high-power radio-frequency devices.

## Conclusions

In summary, we fabricated a bonded Si/diamond with 0.98 nm interlayer thickness, using single-side Si activation and post-bonding annealing strategies, reaching an ITC of 200.7 MW $m^{-2}$ $K^{-1}$. This requires two ingredients at once: a Si-rich amorphous interlayer for subsequent recrystallization during annealing and strengthened Si–C bonding that gives interfacial vibrational modes to bridge the mismatched phonon spectra on the two sides. Recrystallization can lower the extra thermal resistance of the interlayer and increase ITC, while the emergence of new interfacial vibrational modes helping to enhance phonon transmission sets the upper bound. Once the interlayer is thin enough, it stops being a resistive slab but becomes a mediating region to be designed, providing valuable insights for improving the ITC by using SAB.

# Methods

**Sample preparation:** A single-crystal diamond with a crystallographic orientation of <001> and dimensions of 8 mm × 8 mm × 0.3 mm was embedded into a custom-fabricated 6-inch Si wafer prepared by laser cutting. The embedded diamond (110) direction was aligned with the (110) flat of the Si wafer. In principle, arbitrary orientation alignment between diamond and the (110) flat of silicon can be achieved by adjusting the turning angle of the laser-cut square pattern. To simply remove the native oxide on silicon, the cleaned silicon wafer was first sputtered for 30 s by an Ar ion beam at 1.5 kV and 100 mA inside a high-vacuum chamber ($<5 \times 10^{-6}$ Pa) alone. The cleaned diamond piece was then transferred into the bonding chamber. After coarse alignment, the Si surface was activated by Ar ion bombardment at 1.5 kV and 100 mA for 90 s. The gap between the silicon wafer and diamond piece was reduced during this step, which allows the sputtered Si to deposit onto diamond in situ when activating the Si surface. It also deposits a Si nanoscale adhesion layer on diamond. Fine alignment was completed within 60 s before a load of 10 000 N was applied and held for 300 s.

**Preparation of the TEM sample:** The Si layer of the bonded samples was thinned to about 2-4 μm by mechanical polishing. A thin lamella across the Si/diamond interface along the [110] directions of Si and diamond was then extracted and further milled by FIB. Milling started at 30 kV. The voltage was gradually reduced to 5 kV with a concurrent decrease in beam current. Final low-dose ion cleaning using a 2 kV ion beam was performed to remove surface damage and obtain an electron-transparent TEM specimen.

**STEM characterization and EELS data acquisition and processing:** The HAADF images, ABF images, low-loss and core-loss EELS data were acquired at 300 kV using an aberration-corrected JEM-ARM300F GRAND ARM. Vibrational spectrum data were acquired on a Nion U-HERMES200 microscope equipped with a monochromator and aberration correctors. It was operated at 60 kV to minimize beam damage and improve energy resolution. The probe convergence semi-angle of 35 mrad and collection semi-angle of 24.9 mrad were adopted[58]. Phonon spectra presented in Figs 4a, b were collected using a normal on-axis configuration. Spectral mapping across a 16 nm interfacial region employed an energy dispersion of 0.5 meV/channel. The acquisition time for each spectrum was approximately 30 minutes. All acquired spectra underwent sequential processing through Gatan Microscopy Suite® and custom MATLAB toolboxes[59]. For core-level EEL spectra and the vibrational spectra, power-law fitting was utilized to subtract the background. To mitigate the broadening effect from the finite energy resolution, we applied Lucy-Richardson deconvolution using the zero-loss peak (ZLP) as the point spread function. Gaussian noise reduction was achieved via the block-matching and 3D filtering (BM3D) algorithm. The spatial drift was corrected by interface alignment and accumulation of parallel-interface spectra to enhance the signal-to-noise.

**TDTR measurement and processing:** We mechanically polished the Si layer of the Si/diamond sample to a thickness below 1 μm. A 100 nm-thick Al layer was then deposited on the sample surface by magnetron sputtering to serve as the transducer layer. A clean sapphire piece was placed next to the test samples in the chamber during Al deposition for independent thickness measurement of the Al film. TDTR measurements use an ultrashort laser pulse train of 150 fs duration. The pulses have a repetition rate of 80 MHz and a wavelength of 780 nm. The beam is split into a pump beam and a probe beam. The pump beam is modulated by an electro-optic modulator, while the probe beam is modulated by a mechanical chopper. The pump beam is modulated between 100 kHz and 20 MHz to generate periodic heating on the sample surface. The mechanical chopper modulates the probe beam at 200 Hz. A photodiode records the reflectance change of the probe beam against pump-probe delay time and an rf lock-in amplifier captures the modulated signals. We extract the ITC by matching the measured in-phase and out-of-phase signal ratio ($-V_{in}/V_{out}$) to predictions from a diffusive thermal model. After measuring the thermal conductivity of a sapphire sample to confirm the experimental setup is functioning properly[60], we conducted TDTR measurements on our intended samples.

We calculated the sensitivity of the TDTR ratio signal to various parameters using the thermal model (Fig. S7) and found that ITC of Si/diamond shows sufficient sensitivity. We performed stand-alone measurements to obtain the thermal conductivities of the Si film and diamond substrate before ITC measurements (Fig. S8). Three random positions were measured before and after annealing (Fig. S9). Picosecond ultrasonic measurements were performed at each site to determine the thickness of the Si layer to reduce uncertainty originating from the thickness variation of the Si overlayer. The pump beam was modulated at 2.8 MHz. In our analysis, ITC of Al/Si and Si/Diamond are the only fitting parameters, with all other parameters obtained from either the literature or stand-alone measurements mentioned above. The total uncertainty ($U_t$) comprises systematic uncertainty ($U_s$) and measurement uncertainty ($U_m$). Assuming the two contributions are independent and uncorrelated, the total uncertainty is obtained as $U_t = \sqrt{{U_s}^2 + {U_m}^2}$. Based on sensitivity analysis, the as-bonded sample has a systematic uncertainty of 15.0% and a measurement uncertainty of 5.5%, yielding a combined standard uncertainty of ~16.0%. For the annealed sample, the estimated systematic uncertainty is 25.0%, and the measurement uncertainty is 9.3%, giving a combined standard uncertainty of ~26.7%.

## Data availability

The data of this study are available from the corresponding author upon reasonable request.

### Author Contributions

Y.Y. wrote the paper under the direction of Z.Z.W. and P.G. and with the help of B.Y.L.. Y.Y. bonded the sample with the guidance of Z.Z.W.. Y.Y. and Z.T.L. prepared the TEM sample. Z.T.L. performed the TEM experiment. Y.Y. performed the STEM-EELS experiment and data analysis with the guidance of P.G. G.Y. performed the annealing experiment under the guidance of L.L. Z.M. and W.D.Z. performed the TDTR test and relevant analysis; P.G. and Z.Z.W. conceived the project. All authors have given approval to the final version of the manuscript.

### Funding Sources

This work is supported by the National Natural Science Foundation of China (52125307).

## Notes

The authors declare no competing financial interest.

### ACKNOWLEDGMENT

P.G. acknowledges the support from the New Cornerstone Science Foundation through the XPLORER PRIZE. The authors acknowledge the Electron Microscopy Laboratory of Peking University for the electron microscopy and Suzhou Ultra-wafer Co., Ltd..

# Figures

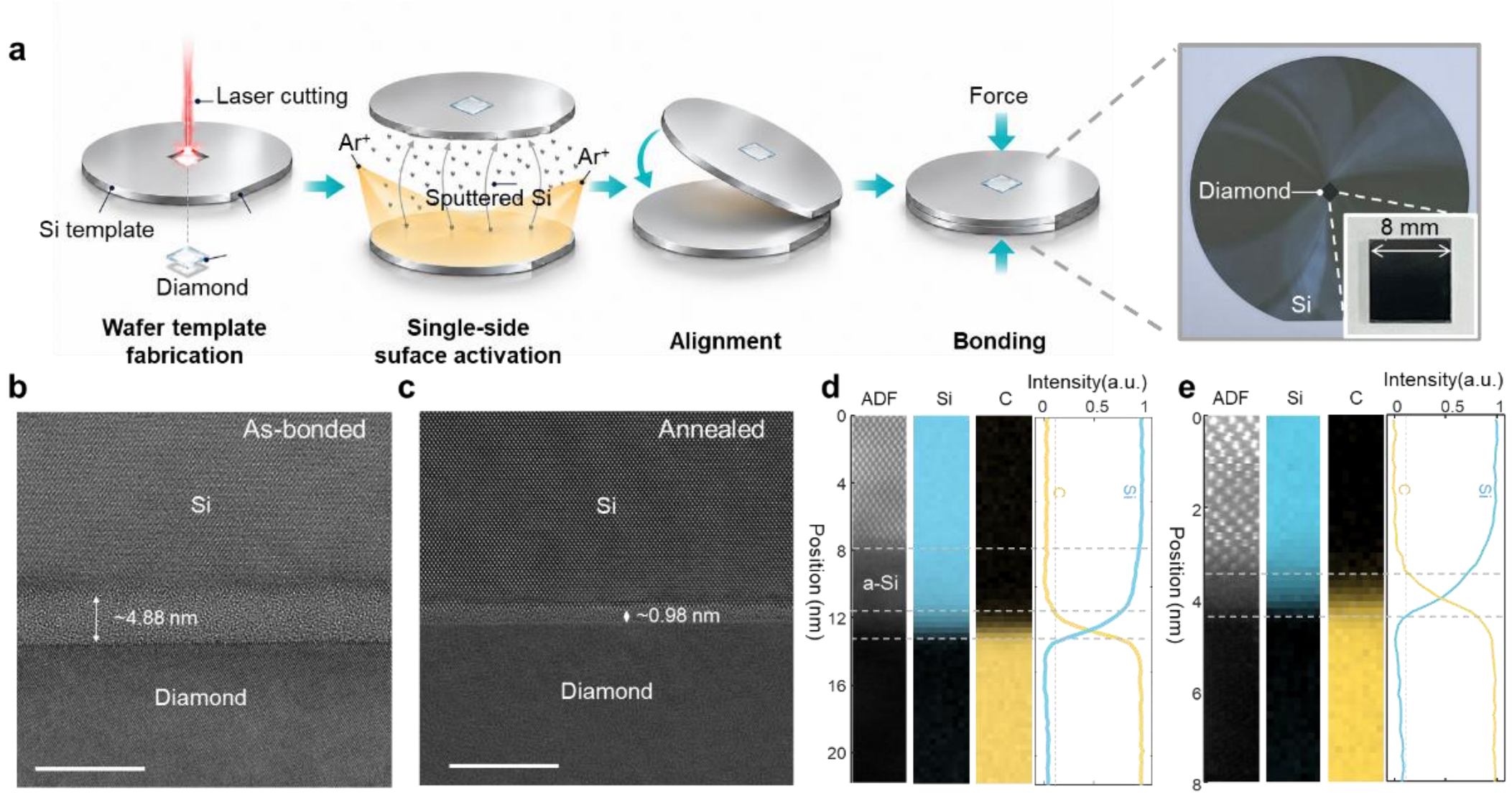

**Fig. 1 | Single-sided activation bonding of Si and diamond and interfacial structure before and after annealing.** (a) Schematic of the bonding process. The grey box and enlarged inset show the bonded specimen with a size of 8 mm×8 mm, showing no visible voids. (b,c) High-resolution TEM images of the as-bonded (b) and 1000 °C-annealed (c) samples. Scale bars, 10 nm. (d,e) Si and C elemental maps obtained by integrating the $Si\text{-}L_{2,3}$ and C-K edge signals of STEM–EELS, with corresponding line profiles of intensity for the as-bonded (d) and 1000 °C-annealed (e) samples.

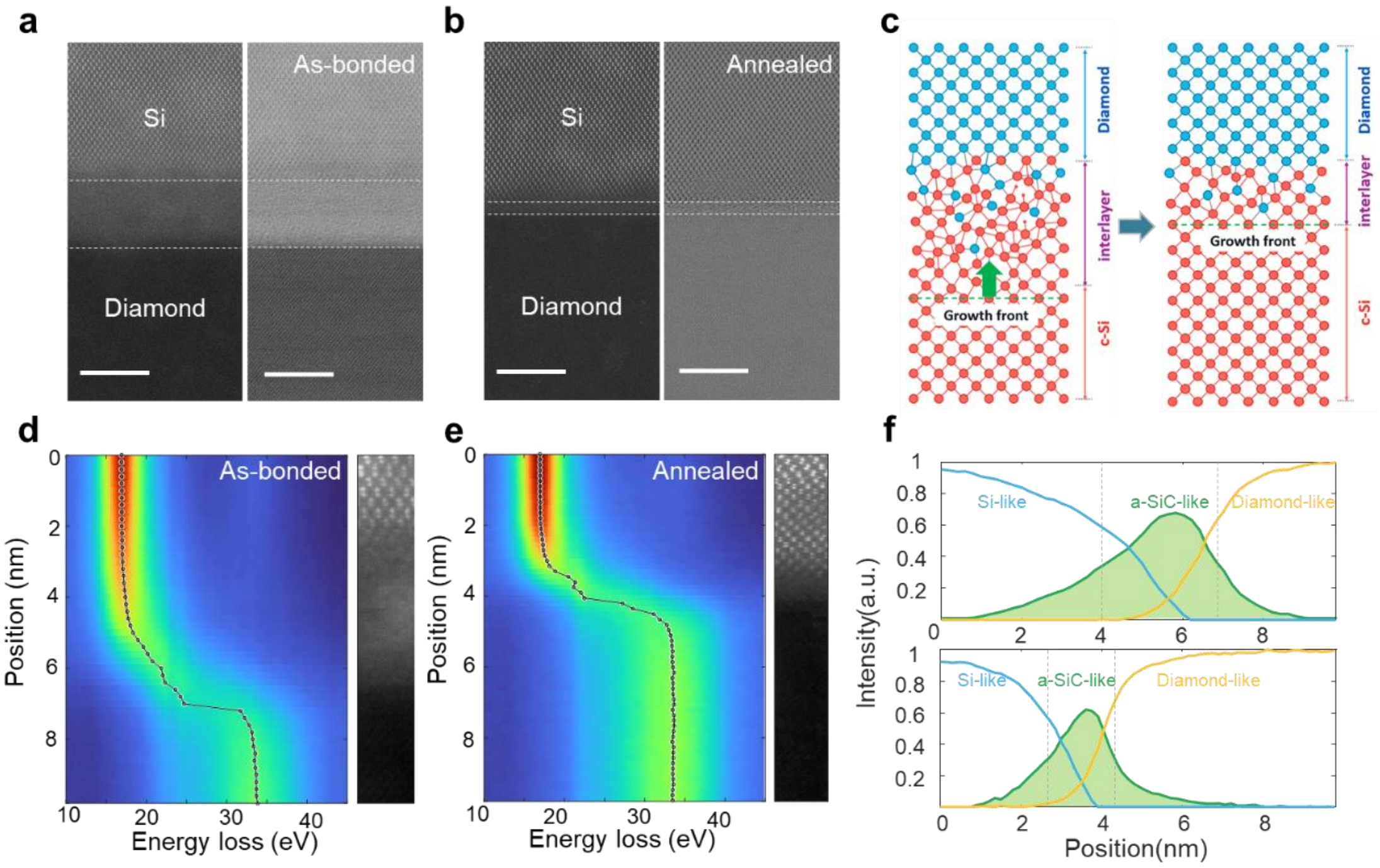

**Fig. 2 | Atomic-scale structure, solid-phase epitaxial growth and plasmon response of the Si/diamond interface before and after annealing.** (a,b) HAADF images (left) and simultaneously acquired ABF images (right) of the as-bonded (a) and 1000 °C-annealed (b) interfaces. Scale bars, 5 nm. (c) Schematics of the solid-phase epitaxial growth in the Si-rich amorphous region during annealing: the amorphous region recrystallizes using the crystalline Si substrate as a template, with the growth front advancing toward the diamond side. (d,e) Low-loss spectra (left) and simultaneously acquired HAADF images of the as-bonded (d) and annealed (e) interfaces. The open circles mark the main plasmon peak energy at each probed position across the interface, with the connecting line serving as a guide to the eye. (f) MLLS fitting using crystalline Si, amorphous SiC and diamond reference spectra. The FWHM of the a-SiC-like component decreases from 3.1 nm in the as-bonded sample (top) to 1.7 nm after annealing (bottom).

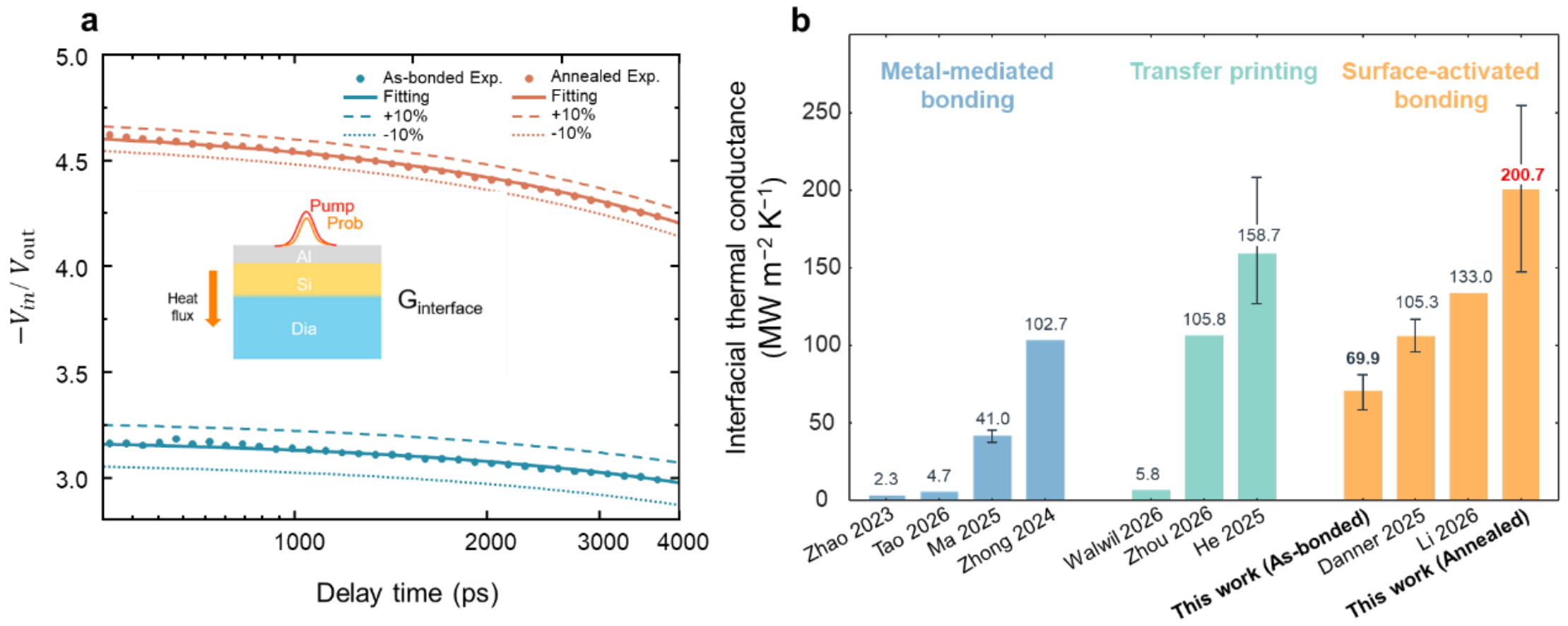

**Fig. 3 |** Measurement and benchmarking of thermal conductance across bonded Si/diamond interfaces. (a) TDTR setup (inset), representative experimental data (symbols) and best-fit heat-transport model responses (solid curves) for the as-bonded sample (blue) and the 1000 °C-annealed sample(red). Dashed and dotted curves show model responses with the Si/diamond ITC perturbed by $\pm 10\%$. (b) ITC values for Si/diamond structures fabricated by metal-mediated bonding[17,18,47,48], transfer printing[19,49,50] and surface-activated bonding[27,52]. Values for this work are averages over randomly selected measurement locations and are 69.9 $MW\ m^{-2}\ K^{-1}$ for the as-bonded state and 200.7 $MW\ m^{-2}\ K^{-1}$ after annealing at 1000 °C for 2 h. The error bars are estimated uncertainties.

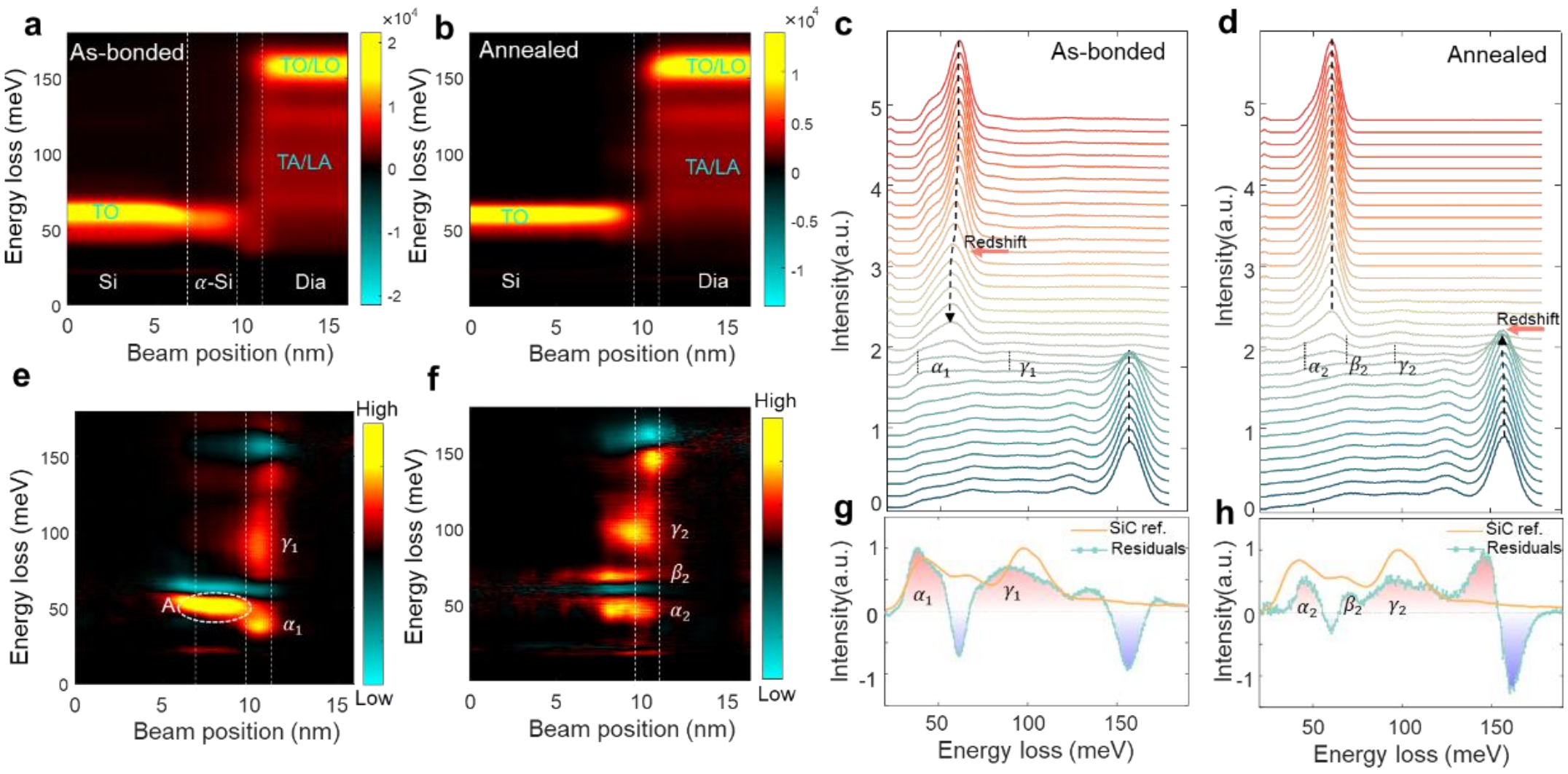

**Fig. 4 | Vibrational electron energy-loss spectra and interfacial vibrational modes before and after annealing.** (a,b) Spatially resolved vibrational EELS for the as-bonded (a) and 1000 °C-annealed (b) samples, acquired across Si, the interlayer and diamond; white dashed lines mark the boundaries of the amorphous regions. (c,d) Vibrational line profiles normal to the interface. Dashed arrows indicate the softening at the interface relative to crystalline bulk, ~5 meV from crystalline Si into the amorphous Si in the as-bonded sample, and ~2 meV for the highest-energy optical phonon of diamond in the annealed sample. (e,f) Interfacial residual spectra for the as-bonded (e) and 1000 °C-annealed (f) samples after fitting with bulk Si and diamond reference spectra acquired away from the interface. Features A, $\alpha_1$ and $\gamma_1$ are observed in the as-bonded sample, and features $\alpha_2$, $\beta_2$ and $\gamma_2$ appear in the annealed sample. (g,h) Comparison of the residual spectra at the position of 10.5 nm in (e,f) with a bulk crystalline SiC vibrational reference spectrum. The residual spectrum of the annealed interface more closely resembles the SiC reference than that of the as-bonded interface